\documentclass[10pt,letterpaper,twocolumn]{article}
\usepackage[letterpaper,textwidth=7in,textheight=9in,columnsep=0.375in,centering]{geometry}
\usepackage[T1]{fontenc}
\usepackage{newtxtext}
\usepackage{helvet}
\usepackage{courier}
\usepackage[hyphens]{url}
\usepackage{graphicx}
\usepackage[authoryear,round]{natbib}
\AtBeginDocument{\let\cite\citep\setcitestyle{aysep={}}}
\usepackage{caption}
\usepackage{booktabs}
\usepackage{amsmath,amssymb,amsthm,mathtools}
\usepackage{tikz}
\newtheorem{theorem}{Theorem}
\newtheorem{lemma}[theorem]{Lemma}
\newtheorem{proposition}[theorem]{Proposition}

\theoremstyle{definition}
\newtheorem{definition}[theorem]{Definition}
\newtheorem{example}[theorem]{Example}
\theoremstyle{remark}

\newcommand{\R}{I}
\newcommand{\D}{D}
\newcommand{\Conv}{\operatorname{Conv}}
\newcommand{\EF}{\mathrm{EF}}

\newcommand{\fPO}{\mathrm{fPO}}
\newcommand{\RPO}{\mathrm{R\mbox{-}PO}}
\newcommand{\RfPO}{\mathrm{R\mbox{-}fPO}}
\newcommand{\GPO}{\mathrm{G\mbox{-}PO}}
\newcommand{\GfPO}{\mathrm{G\mbox{-}fPO}}

\title{Fair Division with Convertible Resources}
\author{
  Rong Luan\textsuperscript{1},\quad Minming Li\textsuperscript{2},\quad Xiaohui Bei\textsuperscript{1}\\[4pt]
  \small\textsuperscript{1}School of Physical and Mathematical Sciences, Nanyang Technological University\\
  \small\textsuperscript{2}Department of Computer Science, City University of Hong Kong\\
  \small luan0020@e.ntu.edu.sg, minming.li@cityu.edu.hk, xhbei@ntu.edu.sg
}
\date{}

\begin{document}

\maketitle

\begin{abstract}
Indivisibility of resources is a fundamental obstacle to exact fairness in fair division, yet in many applications an indivisible item can be made shareable and hence divisible by reorganization or transformation. Such a conversion, however, may destroy value or create additional cost. Motivated by this trade-off, we study fair division with convertible items: goods or chores are initially indivisible, but items are allowed to be converted into divisible resources and allocated fractionally, subject to a multiplicative penalty. A converted good retains an $\alpha$ fraction of its value ($0<\alpha\leq 1$), whereas a converted chore incurs $\alpha$ times its original cost ($\alpha\geq 1$).

Our central question is how many conversions are needed to guarantee exact
envy-freeness. For additive goods with $n$ agents, we show that converting at most
$n\lceil 1/\alpha\rceil$ items always suffices, independently of the total
number of items. Moreover, for every fixed $\alpha\in(0,1]$, there are instances
requiring a number of conversions linear in the number of agents, so this
dependence on $n$ is asymptotically tight. For additive chores with $n$ agents, we show that $n-1$ conversions always suffice, while $\left\lceil (n-1)/\alpha\right\rceil$ may be necessary; hence, the dependence on $n$ is again asymptotically tight for every fixed $\alpha$. Finally, we examine Pareto efficiency and show that envy-freeness is compatible with a natural restricted Pareto optimality guarantee, but may conflict with stronger Pareto requirements.
\end{abstract}

\section{Introduction}
Fair division studies how resources or responsibilities should be allocated among agents with different preferences. The resources may be goods, which agents wish to receive, or chores, which they wish to avoid. Such problems arise in settings ranging from inheritance and asset division to the allocation of computing resources, facilities, and tasks. Among the many notions of fairness, envy-freeness (EF) is one of the most natural: every agent should weakly prefer her own allocation to that of any other agent.

The possibility of achieving envy-freeness depends strongly on whether resources are divisible. When resources can be allocated fractionally, envy-free allocations often exist and can be found using classical procedures such as cut-and-choose. For indivisible goods, however, exact envy-freeness may fail to exist even in the simplest instances where multiple agents are dividing one indivisible item. This has motivated relaxed notions such as envy-freeness up to one good (EF1) allocations, which always exist and can be computed efficiently under standard assumptions~\cite{lipton04}.

EF1 is often viewed as an appropriate response to the inherent discreteness of indivisible resources. Nevertheless, in some applications, it can provide little practical reassurance. Consider a university allocating a single valuable piece of scientific equipment among several laboratories. If the equipment is treated as strictly indivisible, assigning it to any one laboratory is EF1. Yet this allocation is unlikely to be regarded as genuinely fair. One laboratory receives the entire resource, while all others receive nothing. The formal EF1 guarantee does not address the main source of dissatisfaction.

In practice, the university may instead \emph{convert} the equipment into a centrally managed facility, standardizing its configuration and introducing a reservation system so that laboratories can share usage time. Although standardization may reduce the equipment's value to each laboratory by limiting customization, this loss may be acceptable because sharing enables stronger fairness guarantees. A similar trade-off arises in classroom scheduling: one-hour slots initially intended for exclusive use can be converted into shorter bookings shared by multiple student groups. Setup and transition overhead reduce the effective value of each converted slot. Since different groups value time slots differently, the university must decide which slots to convert while keeping the number of conversions small.
Similar issues arise for chores division, too. For example, responsibility for maintaining a facility may initially be assigned to one department as a single task. It can instead be divided through a rotating schedule. This makes the responsibility shareable, but the total cost of the task may increase due to coordination and duplication. 

These examples suggest that divisibility should not always be treated as a fixed property of a resource, but sometimes as a design choice. A decision maker may convert selected indivisible items into shareable ones through modification or partitioning, at the cost of reducing their value for goods or increasing their burden for chores. This creates a middle ground between keeping all items indivisible, where exact envy-freeness may be impossible, and converting everything, which may cause unnecessary loss. The decision maker can instead convert only a small number of carefully chosen items to restore envy-freeness.

Motivated by this observation, we introduce the model of \emph{fair division with convertible items}. Under this model, all items to be allocated are initially indivisible, but the decision maker may select a subset of items and convert them into divisible resources. Converting an item affects its value for every agent by a multiplicative factor $\alpha$, which is at most one for goods and at least one for chores. Once converted, the item can be allocated fractionally among the agents. 

This model treats the loss of value and the number of
conversions as two related but distinct concerns.
The factor $\alpha$ measures how damaging each conversion is, while the number of converted items measures how extensively the original instance must be modified. With bounded item values or costs, limiting conversions also bounds their direct welfare impact, while the converse need not hold. We ask whether a small number of conversions always suffices for envy-freeness, how this number depends on the number of agents $n$ and the conversion factor $\alpha$, and whether the resulting fair allocations can also satisfy suitable efficiency guarantees.

\subsection{Our Contributions}
We answer these questions for both goods and chores with additive valuations. We show that it is possible to guarantee envy-freeness with a number of conversions that depends only on the number of agents and the conversion factor, not on the total number of items. 

\paragraph{Goods.}
For $0<\alpha\leq 1$, our main result is that converting at most
$n\lceil 1/\alpha\rceil$ goods always suffices for envy-freeness. In
particular, the guarantee is independent of the number of goods: for fixed
$n$ and $\alpha$, an arbitrarily large collection can be divided while
converting only a bounded number of goods. For two agents, we improve the
$2\lceil 1/\alpha\rceil$ guarantee obtained from the general result to
$\lceil(1+\alpha)/(2\alpha)\rceil$ conversions, and this sharper bound is
tight for $\alpha\in[1/3,1]$. All upper bounds are constructive and the desired allocations can be computed in polynomial time.
Conversely, for every fixed
$\alpha\in(0,1)$, we construct identical-valuation instances requiring
$\Omega_\alpha(n)$ conversions. More precisely, as $n\to\infty$, the
construction requires
$\left(\frac{\ln(1/\alpha)}{1-\alpha}+o(1)\right)n$
goods to be converted to obtain an envy-free allocation. Together, the upper and
lower bounds show that the worst-case number of conversions is
$\Theta_\alpha(n)$ for every fixed $\alpha \in (0,1]$.

The general upper bound is proved by using converted goods to simulate the bounded monetary subsidies known to suffice for envy-freeness. The main difficulty is that, unlike money, a converted good may be valued very differently across agents: a good that provides little compensation to one agent may be highly valuable to another. Thus, naively using converted goods as subsidies may create additional envy. To overcome this difficulty, we formulate an assignment LP with logarithmic valuation weights. The integrality of the assignment polytope allows us to select pairwise disjoint reserve blocks, one for each agent, while the dual structure yields agent-specific normalizations under which a fraction of each agent's reserve block can implement her subsidy without being valued more highly by any other agent.

\paragraph{Chores.}
For chores division with penalty factor $\alpha\geq 1$, we show that at most $n-1$ conversions always suffice, whereas $\lceil(n-1)/\alpha\rceil$ conversions can be necessary. Note that the upper bound is independent of both the number of chores and the conversion factor. 
The bounds coincide when $\alpha=1$ and differ by a factor of at most $\alpha$ in general.

For the upper bound, we start from an envy-free fractional allocation with at most $n-1$ shared chores and convert precisely those chores. Shrinking their original shares by
a factor of $1/\alpha$ and distributing the residual fractions equally adds the same cost to every bundle from the perspective of each agent, and
therefore preserves envy-freeness.

\paragraph{Efficiency.}
Lastly, we study whether envy-freeness can be achieved together with efficiency guarantee such as Pareto optimality in this setting. 
Convertible items create two distinct efficiency benchmarks: a restricted fractional
Pareto optimality that fixes the conversion set, and a global Pareto optimality that permits it to change. We define the corresponding Pareto and fractional Pareto optimality notions. For both goods and chores, we show that converting all items admits an allocation that is simultaneously $\EF$ and restricted Pareto optimal. This compatibility, however, does not extend to arbitrary fixed conversion set: for every $n\geq3$, we construct fixed conversion sets under which every envy-free allocation fails restricted Pareto optimality. For global Pareto optimality, we show that even with two agents, under strictly costly conversion, every envy-free allocation may
fail global Pareto optimality.

All omitted proofs and technical details are provided
in the appendices.

\subsection{Related Work}

\paragraph{Mixed divisible and indivisible resources.}
\citet{Bei2021efm} initiated the algorithmic study of mixed goods and introduced envy-freeness for mixed goods (EFM). Subsequent work has studied maximin-share guarantees~\cite{bei2021maximinmixed}, fairness relaxations and efficiency~\cite{NISHIMURA2025102449,li2024indivisibilityratio,li2024completeprice,kawasesymmetricconvex}, truthful mechanisms~\cite{li2023truthfulmixed}, and best-of-both-worlds guarantees~\cite{bestofbothworldsmixed}. We refer to \citet{mixedsurvey2024} for a survey. \citet{beisubjective} further introduced \emph{subjective divisibility}. Unlike these models, ours treats divisibility as an endogenous and potentially costly decision.

\paragraph{Fair division with limited sharing.}
\citet{bogomolnaia2016dividinggoodsorbadsadditive} showed that an envy-free and fractionally Pareto-optimal allocation exists with at most $n-1$ shared items.
Subsequent work studied the minimization of sharing and its computational complexity~\cite{sandomirskiy2022,bismuthboundedsharing}.
Unlike these models, where sharing preserves item values, our model allows sharing only after conversion, which changes item values or costs by a multiplicative factor $\alpha$.

\paragraph{Subsidies and transfers.}
Monetary subsidies can restore exact envy-freeness for indivisible goods~\cite{fairsubsidy}.
\citet{onedollar} showed that a subsidy of at most one dollar per agent, and at most $n-1$ dollars in total, suffices under normalized additive valuations. Subsequent work has studied subsidy minimization and extended subsidy guarantees to broader valuation domains and fairness notions~\cite{computelimitedsubsidy,
optimalsubsidybounds,onequartereach,treesplitting,
subsidymmsthreeagents,revisitpropsubsidy,
lu2026optimalsubsidyboundsgoods}.
Particularly relevant is \citet{aziz2026cake}, they establish EFM existence via a
cake-to-money reduction using cake pieces of equal
normalized value across agents with positive cake valuations. Unlike their setting with a given cake, we create divisible resources through costly conversion. Our assignment LP replaces the equality requirement with a weaker cross-agent domination property.

\paragraph{Cost-sensitive item sale and sharing.}
Sellable-goods models use proceeds from item sales to restore envy-freeness. \citet{sellablegoods} studied the resulting price of envy-freeness for two agents, while \citet{itemsale} studied welfare maximization subject to envy-freeness. Unlike their model, where a good is sold at a common price $v_0(g)\leq\min_i v_i(g)$, our converted goods retain agent-dependent values $\alpha v_i(g)$.
The two models coincide under identical valuations when $v_0(g)=\alpha v_i(g)$, but differ under heterogeneous valuations. Moreover, we focus on minimizing the number of conversions rather than maximizing social welfare.

\citet{biswascostsensitive} study cost-sensitive sharing, focusing on goods and MMS-type guarantees under an exogenous sharing cap of $k$ agents per good. In contrast, our model covers both goods and chores, endogenously selects items for conversion, and allows arbitrary fractional sharing subject
to a multiplicative penalty.

\section{Preliminaries}
In a fair division instance, assume there is a set $M = \{1,...,m\}$ of indivisible items, to be allocated among a set $N = \{1,...,n\}$ of agents. We consider both goods and chores settings. In the goods setting, each agent $i$ has a nonnegative additive valuation $v_{i,g} \geq 0$ for every good $g$. While in the chores setting, each agent $i$ has a nonnegative additive cost $c_{i,g} \geq 0$ for every chore $g$.

\paragraph{Convertible Items.} All items in $M$ are initially indivisible. However, the decision maker may select a subset of items to be converted into divisible items that can be shared fractionally among agents. The conversion process is costly, and we introduce a penalty factor $\alpha$ to account for the potential loss in value or inefficiencies associated with sharing. Specifically, when an item is converted into a divisible item, its value is multiplied by $\alpha$, where $0<\alpha \leq 1$ in the goods setting and $\alpha \geq 1$ in the chores setting. For all polynomial-time claims, we assume that valuations, costs, and $\alpha$ are rational and encoded in binary.

An allocation under this instance is thus defined via two steps. First, we select a subset $\D \subseteq M$. These items are to be converted into divisible items that can be shared fractionally among agents. Fixing the set of converted items $\D$, it generates a new problem instance $M' = \text{Conv}(M,\D)$ of mixed resources. Specifically, $M'$ can be partitioned into two disjoint sets: $\R = M \setminus \D$ contains the indivisible items and $\D$ contains the converted divisible items.

For each agent $i \in N$ and item $g \in M$, define the effective utility in the converted instance by 
\[
    u_i(g)
    :=
    \begin{cases}
        v_{i,g}, & g \in \R,\\ 
        \alpha \cdot v_{i,g}, & g \in \D,
    \end{cases}
\quad \text{for goods,}\]

and

\[
    u_i(g)
    :=
    \begin{cases}
        c_{i,g}, & g \in \R,\\ 
        \alpha \cdot c_{i,g}, & g \in \D,
    \end{cases}
\quad \text{for chores.}\]

Once the instance $M'$ is generated, an allocation $A =\{A_1, ..., A_n\}$ is a partition of the items in $M'$. 
Let $p_{i,g} \in [0,1]$ represent the portion of item $g \in M'$ allocated to agent $i$, satisfying $\sum_{i \in N} p_{i,g} = 1$ for each item $g$. When $g \in \R$ is an indivisible item, we require $p_{i,g} \in \{0,1\}$ for all $i \in N$. When $g \in \D$ is a divisible item, we allow $p_{i,g} \in [0,1]$. In this paper we assume additive valuations for the agents, agent $i$'s utility for receiving mixed bundle $A_i$ is $u_i(A_i) = \sum_{g \in M'} p_{i,g} u_i(g)$.

\paragraph{Fairness Notions.} We formally define the notion of envy-freeness (EF) in both goods and chores settings. 

\begin{definition}[Envy-freeness]
    An allocation is envy-free if every agent prefers their own bundle of items to any other agent's bundle, i.e. for every $i,j \in N$, $$u_i(A_i) \geq u_i(A_j) \qquad \text{in the goods setting,}$$

    and 

    $$u_i(A_i) \leq u_i(A_j) \qquad \text{in the chores setting.}$$
\end{definition}

We will frequently first prove our results under the assumption that all values or costs are strictly positive: $v_{i,g} > 0$ in the goods setting and $c_{i,g}>0$ in the chores setting. Given a nonnegative goods instance $v$, for each integer $\tau \geq 1$, define the perturbed instance $v^{(\tau)}$ by
\[
    v^{(\tau)}_{i,g} := v_{i,g} + \frac{1}{\tau}.
\]
Then $v_{i,g}^{(\tau)}>0$ for every agent $i$ and good $g$, and $v_{i,g}^{(\tau)}\to v_{i,g}$ as $\tau\to\infty$. The following compactness argument allows us to remove the strict-positivity assumption. 

\begin{lemma}[Perturbation and compactness]\label{lem:perturbation}
Fix $K \in \mathbb{Z}_{\ge 0}$. Let $v$ be a nonnegative goods instance, and for each
integer $\tau \ge 1$ define the perturbed instance
\[
    v_{i,g}^{(\tau)} := v_{i,g} + \frac{1}{\tau}.
\]
If, for every $\tau \ge 1$, the perturbed instance $v^{(\tau)}$ admits an EF
mixed allocation with at most $K$ converted goods, then the original instance
$v$ also admits an EF mixed allocation with at most $K$ converted goods.
\end{lemma}

The proof fixes, along a subsequence, the conversion set and the integral allocation of unconverted items, then takes a limit of the fractional shares in a product of simplices. The $\EF$ inequalities are closed under this limit.

The analogous statement for chores follows by using the perturbation $c_{i,g}^{(\tau)}:= c_{i,g} + \frac1\tau >0$. Replacing $v$ by $c$ and reversing the $\EF$ inequalities leaves the compactness proof unchanged. The full proof appears in Appendix~\ref{app:perturbation}.

\paragraph{Efficiency Notions.} We use \emph{Pareto Optimality (PO)} as the efficiency criterion. For goods, an allocation is Pareto dominated by $A'$ if $u_i(A_i') \geq u_i(A_i)$ for every agent $i$, with strict inequality for at least one agent. For chores, where $u_i$ denotes disutility, $A$ is Pareto dominated by $A'$ if $u_i(A_i') \leq u_i(A_i)$ for every agent $i$, with strict inequality for at least one agent.
An allocation is considered \emph{Pareto Optimal (PO)} if it is not Pareto-dominated by any other allocation. \emph{Fractional-Pareto Optimality (fPO)} is a stronger notion, requiring that an allocation not be Pareto-dominated by any discrete or fractional allocation, where all items are considered to be divisible.

The convertible-item model distinguishes whether a dominating allocation must
keep the conversion set fixed (\emph{restricted}) or may change it
(\emph{global}).

\begin{definition}[Restricted Pareto optimality]
Fix $\D\subseteq M$. An allocation $A$ of $\Conv(M,\D)$ is \emph{$\RPO$} if no
other allocation of the same converted instance Pareto dominates it. It is
\emph{$\RfPO$} if this remains true when every item, including those outside
$\D$, may be allocated fractionally.
\end{definition}

\begin{definition}[Global Pareto optimality]
An allocation $A$ of $\Conv(M,\D)$ is \emph{$\GPO$} if no allocation of
$\Conv(M,\D^*)$, for any $\D^*\subseteq M$, Pareto dominates it. It is
\emph{$\GfPO$} if this remains true when every item may be allocated
fractionally.
\end{definition}

In the definition of $\GfPO$, we may assume without loss of generality that
the dominating allocation converts no items, i.e., $\D^*=\emptyset$. Indeed,
the fractional relaxation already allows every item to be divided, while
conversion weakly decreases its value for goods and weakly increases its cost
for chores. Consequently, $\GfPO$ coincides with $\fPO$ in our model, and we
use $\fPO$ to denote both notions henceforth.

The implications are
\[
\begin{tikzpicture}[baseline=(current bounding box.center)]
    \node (fpo) at (0,0) {$\fPO$};
    \node (gpo) at (1.65,0.48) {$\GPO$};
    \node (rfpo) at (1.65,-0.48) {$\RfPO$};
    \node (rpo) at (3.30,0) {$\RPO$};
    \node[rotate=17] at (0.82,0.24) {$\Longrightarrow$};
    \node[rotate=-17] at (0.82,-0.24) {$\Longrightarrow$};
    \node[rotate=-17] at (2.47,0.24) {$\Longrightarrow$};
    \node[rotate=17] at (2.47,-0.24) {$\Longrightarrow$};
\end{tikzpicture}
\]
while $\GPO$ and $\RfPO$ are generally incomparable (see Appendix~\ref{app:efficiency-notions}).

\section{Envy-freeness with Convertible Goods}

In this section, we focus on the allocation of goods, i.e., when agents have nonnegative and additive valuations, and the conversion rate is $0<\alpha\leq 1$. 
Recall that our goal is to determine how many goods must be converted to achieve an envy-free allocation.
We first consider a simple case of two agents, and show that converting at most $\lceil \frac{1+\alpha}{2\alpha} \rceil$ goods suffices. We then prove the main result for any number of agents, showing that converting at most $n\lceil 1/\alpha \rceil$ goods is sufficient to obtain an envy-free allocation. 

\subsection{Two Agents}
When there are only two agents, a number of algorithms are known to compute a fair allocation for either divisible or indivisible items, such as the cut-and-choose algorithm or the adjusted-winner algorithm. This allows us to derive the first existence result below.

\begin{proposition}\label{prop:two-agents}
For two agents and any $0<\alpha\leq 1$, converting at most
\[
    K
    :=
    \left\lceil\frac{1+\alpha}{2\alpha}\right\rceil
\]
goods suffices to obtain an envy-free allocation, and such an allocation can also be found in polynomial time.
\end{proposition}

\begin{proof}[Proof idea]
Let agent \(1\) order the goods by nonincreasing value. If \(m\le K\),
convert all goods and divide them equally. Otherwise, reserve the \(K\)
most valuable goods and greedily partition the remaining goods into two
bundles \(P,Q\). Their value difference satisfies $\delta:=|v_1(P)-v_1(Q)|\le v_1(g_K)$.
This procedure can be easily done in polynomial time.

If the converted value of the \(K\) reserved goods is at least \(\delta\),
use fractional shares of them to equalize \(P\) and \(Q\). Otherwise, add
\(g_K\) integrally to the less valuable bundle. The choice $K$ guarantees that the remaining difference is at most the converted value
of \(g_1,\ldots,g_{K-1}\), which can therefore eliminate it. Thus agent
\(1\) constructs two equally valued mixed bundles using at most \(K\)
conversions. Agent \(2\) chooses her preferred bundle, yielding an
envy-free allocation. The full proof appears in Appendix~\ref{app:two-agents}.
\end{proof}

The bound in Proposition~\ref{prop:two-agents} is tight when
$\alpha\in[\frac13,1]$. For $\alpha=1$, we have $K=1$, and an instance
consisting of a single good valued positively by both agents requires
that good to be converted. Now consider
$\alpha\in[\frac13,1)$, for which $K=2$.

Choose $r$ with $\alpha<r<1$.
There are two goods $x,y$, and both agents have identical values
\[
    v(x)=1,
    \qquad
    v(y)=r.
\]
Without conversion, it is obvious to see that no EF allocation exists. However, if only $x$ is converted, then the total converted value of $x$ is $\alpha<r$; hence the agent receiving the indivisible good $y$ obtains strictly more value than the other agent can obtain from all of $x$.
If only $y$ is converted, then the total converted value of $y$ is $\alpha r<1$; hence a similar conclusion follows.
Thus at least two goods must be converted to satisfy EF, matching the
upper bound $K=2$.

\subsection{Any Number of Agents}
We now move to the general case of $n$ agents. Our goal is to show that 
it suffices to convert only a small number of goods to obtain an envy-free allocation. Denote $L := \lceil 1/\alpha \rceil$, our main result is the following.

\begin{theorem}
\label{thm:goods-upper}
For every goods instance and every $0<\alpha\leq 1$, converting at
most $nL$ goods suffices to obtain an envy-free allocation. Moreover, such an allocation can be computed in polynomial time.
\end{theorem}

This theorem shows that full envy-freeness can always be restored by converting a subset of goods whose size depends only on $n$ and $\alpha$, and independent of $m$.
This result applies especially to the case when a few agents are dividing a large number of items, showing that converting a small set of items suffices to produce an envy-free allocation.~\footnote{Note that this bound does not recover the $n=2$ result shown in Proposition~\ref{prop:two-agents}: instead of $2L$, Proposition~\ref{prop:two-agents} shows that only $K \leq L$ conversions suffice to produce an envy-free allocation for two agents.}

The main idea of the proof is to reduce the mixed conversion problem to the construction
of a small set of converted goods that can fractionally simulate monetary
subsidies. This allows us to apply the known result that envy-free allocations exist with bounded subsidies~\cite{onedollar}.

\begin{definition}[Subsidy-compatible reserve system]
A family of pairwise disjoint sets $H_1,\ldots,H_n\subseteq M$ is called an \emph{$\alpha$-subsidy-compatible reserve system} if, writing
$\D=\bigcup_{i\in N}H_i$, there exist normalization factors
$\beta_i>0$ for $i\in N$ and numbers $q_h>0$ for $h\in\D$ such that,
for the normalized valuations
\[
    \widehat v_i(g):=\frac{v_i(g)}{\beta_i},
\]
the following conditions hold:
\begin{enumerate}
    \item every unreserved good has normalized value at most one:
    \[
        \widehat v_i(g)\leq 1
        \qquad
        \forall i\in N,\ \forall g\in M\setminus \D;
    \]
    \item each agent values the goods in her own reserve block exactly at
    their common upper bounds:
    \[
        \widehat v_i(h)=q_h
        \qquad
        \forall i\in N,\ \forall h\in H_i;
    \]
    \item every agent values each reserved good at no more than its common
    upper bound:
    \[
        \widehat v_k(h)\leq q_h
        \qquad
        \forall i,k\in N,\ \forall h\in H_i;
    \]
    \item each reserve block has enough converted value to cover one unit of
    subsidy:
    \[
        \alpha\sum_{h\in H_i}q_h\geq 1
        \qquad
        \forall i\in N.
    \]
\end{enumerate}
\end{definition}

The next lemma is the central conversion step. It shows that once such a
reserve system exists, the converted goods can replace monetary subsidies and produce an envy-free allocation.

\begin{lemma}[Subsidy-compatible conversion]
\label{lem:subsidy-compatible-conversion}
Suppose there exists an $\alpha$-subsidy-compatible reserve system
$H_1,\ldots,H_n$. Then converting the goods in $\D=\bigcup_{i\in N}H_i$ suffices to obtain an envy-free mixed allocation.
\end{lemma}

\begin{proof}[Proof idea]
Fix witnesses \((\beta_i)_{i\in N}\) and \((q_h)_{h\in\D}\), and write
\(\widehat v_i=v_i/\beta_i\). Apply the one-dollar subsidy
theorem~\cite{onedollar} to the unreserved goods \(M\setminus\D\). Since
every such good has normalized value at most one, it yields an integral
allocation \((\R_i)_{i\in N}\) and subsidies \(s_i\in[0,1]\) satisfying
\[
    \widehat v_i(\R_i)+s_i
    \ge
    \widehat v_i(\R_j)+s_j
    \qquad \forall i,j\in N.
\]

For each agent \(i\), define
\[
    C_i:=\alpha\sum_{h\in H_i}q_h\ge 1,
    \qquad
    \lambda_i:=\frac{s_i}{C_i}\in[0,1].
\]
For every \(h\in H_i\), allocate a \(\lambda_i\)-fraction to agent \(i\)
and split the remaining fraction equally among all agents. By
subsidy-compatibility, the targeted part of \(H_i\) gives agent \(i\)
normalized value exactly \(s_i\), while every agent values it at most
\(s_i\). Moreover, from the perspective of any agent \(k\), the equal
residual split contributes the same value \(E_k\) to every bundle.
Consequently, for every \(i,j\in N\),
    \[\widehat u_i(A_i)
    =
    \widehat v_i(\R_i)+s_i+E_i
    \ge
    \widehat v_i(\R_j)+s_j+E_i
    \ge
    \widehat u_i(A_j).\]
Thus the resulting mixed allocation is envy-free under the normalized
valuations, and multiplying by the positive factors \(\beta_i\) preserves
all envy comparisons. The full proof appears in Appendix~\ref{app:subsidy-conversion}
\end{proof}

With Lemma~\ref{lem:subsidy-compatible-conversion} in hand, the proof of the main theorem reduces to constructing a small subsidy-compatible reserve system. This can be done using a logarithmic assignment linear program, as shown in the next lemma.

\begin{lemma}[Existence of subsidy-compatible reserve systems]
\label{lem:exist-compatible-reserve}
Let $L=\lceil 1/\alpha\rceil$. If $v_i(g)>0$ for all $i\in N$ and
$g\in M$, and $|M|\geq nL$, then there exists
an $\alpha$-subsidy-compatible reserve system
$H_1,\ldots,H_n$ with $|H_i|=L$ for every $i\in N$.
\end{lemma}

\begin{proof}
The proof consists of three steps: selecting the reserve blocks, constructing the normalization witnesses, and verifying subsidy-compatibility.

\paragraph{Selecting the reserve blocks.}
Consider the following assignment linear program
\[
\begin{aligned}
    \max \quad
        & \sum_{i\in N}\sum_{g\in M} x_{ig}\log v_i(g) \\
    \text{s.t.}\quad
        & \sum_{g\in M}x_{ig}=L
        && \forall i\in N,\\
        & \sum_{i\in N}x_{ig}\leq 1
        && \forall g\in M,\\
        & x_{ig}\geq 0
        && \forall i\in N,\ \forall g\in M.
\end{aligned}
\]
Since $v_i(g)$ are fixed instance parameters, the objective is linear in $x_{ig}$. All constraints are linear and no integrality constraints are imposed, so the program is a convex optimization problem.
The assumption $|M|\geq nL$ ensures feasibility, and the good-capacity constraints make the feasible region bounded. The feasible region is a bipartite $b$-matching polytope with agent-side degree exactly $L$ and good-side capacity one. Its constraint matrix is totally unimodular and its right-hand side is integral, so every extreme point is integral.
Hence the program has an integral optimal solution $x^*$, with $x^*_{ig}\in\{0,1\}$.

Define $H_i:=\{g\in M:x^*_{ig}=1\}$. Then the sets $H_1,\ldots,H_n$ are pairwise disjoint and each has size $L$.

\paragraph{Constructing the normalization witnesses.}
The dual program of the assignment linear program is
\[
\begin{aligned}
    \min \quad
        & L\sum_{i\in N}a_i+\sum_{g\in M}b_g \\
    \text{s.t.}\quad
        & a_i+b_g\geq \log v_i(g)
        && \forall i\in N,\ \forall g\in M,\\
        & b_g\geq 0
        && \forall g\in M,
\end{aligned}
\]
where the variables $a_i$ are unrestricted. Let $(a,b)$ be an optimal dual
solution satisfying complementary slackness with $x^*$. Define
\[
    \beta_i:=e^{a_i}>0,
    \qquad
    q_g:=e^{b_g}\geq 1,
    \qquad
    \widehat v_i(g):=\frac{v_i(g)}{\beta_i}.
\]
Here $q_g$ is defined temporarily for every good; only the values
$(q_h)_{h\in\D}$ are needed as witnesses in the definition.
The dual constraints imply $\log v_i(g)\leq a_i+b_g$, and hence $\widehat v_i(g)\leq q_g$ for all $ i\in N,\ \forall g\in M$.

\paragraph{Verifying subsidy-compatibility.}
Fix $h\in H_i$. Since $x^*_{ih}=1>0$, complementary slackness makes the
corresponding dual constraint tight: $a_i+b_h=\log v_i(h)$.
Hence
\[
    \widehat v_i(h)
    =
    \frac{v_i(h)}{\beta_i}
    =
    e^{b_h}
    =
    q_h.
\]
Together with $\widehat v_k(h)\leq q_h$ for every $k\in N$, this verifies
the two conditions concerning reserved goods.

Next consider an unreserved good $g\notin \D:=\bigcup_{i\in N}H_i$. Then $\sum_{i\in N}x^*_{ig}=0<1$. By complementary slackness for the capacity constraint of good $g$,
\[
    b_g\left(1-\sum_{i\in N}x^*_{ig}\right)=0 \quad \implies b_g=0.
\]

Therefore $q_g=e^{b_g}=1$, and so $\widehat v_i(g)\leq q_g=1, \forall i\in N$. Thus the unreserved-goods condition holds. Finally, for each reserve block $H_i$, since $q_h\geq 1$ and $|H_i|=L$, we
have
\[
    \alpha\sum_{h\in H_i}q_h
    \geq
    \alpha L
    \geq
    1.
\]
Therefore $(\beta_i)_{i\in N}$ and $(q_h)_{h\in\D}$ witness that
$H_1,\ldots,H_n$ is an $\alpha$-subsidy-compatible reserve system.
\end{proof}

We are now ready to prove our main theorem.

\begin{proof}[Proof of Theorem~\ref{thm:goods-upper}]
Let $L=\lceil 1/\alpha\rceil$, and first suppose that all values are
strictly positive.

If $|M|<nL$, convert every good and give each agent an equal share of every
converted good. All agents then value all bundles equally, so the allocation
is envy-free and uses fewer than $nL$ conversions.

Now suppose that $|M|\geq nL$. By
Lemma~\ref{lem:exist-compatible-reserve}, there exists an
$\alpha$-subsidy-compatible reserve system
$H_1,\ldots,H_n$ with $|H_i|=L$ for every $i\in N$. Lemma~
\ref{lem:subsidy-compatible-conversion} then implies that converting $\D=\bigcup_{i\in N}H_i$ suffices to obtain an envy-free mixed allocation. Because the reserve blocks
are pairwise disjoint, $|\D|=\sum_{i\in N}|H_i|=nL$.

This construction can be done in polynomial time.
The program in Lemma~\ref{lem:exist-compatible-reserve} is a maximum-weight bipartite
$b$-matching problem, and polynomial-bit approximations of the logarithmic weights suffice for exact optimization, since objective values at integral solutions are logarithms of polynomial-bit rationals.
The normalization witnesses can be obtained via rational linear programming in $1/\beta_i$ and $q_h$, with $q_h\geq 1$.
The one-dollar subsidy allocation used in Lemma~\ref{lem:subsidy-compatible-conversion} can
also be computed in polynomial time, after which the
required fractional shares are given explicitly by the
proof of Lemma~\ref{lem:subsidy-compatible-conversion}.

Finally, consider an instance with nonnegative values. For each
$\tau\geq 1$, perturb the values by setting
$v^{(\tau)}_{i,g}=v_{i,g}+1/\tau$. The strictly positive case gives an
envy-free mixed allocation of $v^{(\tau)}$ with at most $nL$ converted goods.
Lemma~\ref{lem:perturbation} therefore yields an envy-free mixed allocation
of the original instance with at most $nL$ converted goods. This perturbation argument proves existence but is not itself algorithmic. Appendix~\ref{app:polynomial-time} gives a Hall-peeling procedure that removes the need for perturbation and computes an envy-free allocation with at most $nL$ conversions in polynomial time.
\end{proof}

\subsection{A Linear Lower Bound}

\begin{theorem}
\label{thm:goods-lower}
Fix $\alpha\in(0,1)$. For every $n\geq 2$, there is an $n$-agent instance
with identical additive valuations in which every envy-free allocation converts
all $m$ goods, where $m=\bigl(\frac{\ln(1/\alpha)}{1-\alpha}+o(1)\bigr)n$
as $n\to\infty$.
\end{theorem}
\begin{proof}[Proof sketch]
Let $\gamma=1-(1-\alpha)/n$, and take $m$ maximal with $\gamma^m>\alpha$.
Every agent values good $r$ at $\gamma^{r-1}/n$. If any goods remain
unconverted, summing the geometric series shows that the most valuable
one exceeds $1/n$ of the total effective value, contradicting envy-freeness. The full proof appears in Appendix~\ref{app:goods-lower}.
\end{proof}

The construction of \citet[Theorem~4]{itemsale} requires $n$ sales in some
instances. Theorem~\ref{thm:goods-lower} quantifies the dependence on $\alpha$.
At $\alpha=1$, exactly $n-1$ conversions are necessary in the worst case:
with $n-1$ identical unit goods, each agent's equal share is below one,
and converting only the shared goods in a limited-sharing EF allocation
always suffices~\cite{bogomolnaia2016dividinggoodsorbadsadditive}.
Together with Theorem~\ref{thm:goods-upper}, this gives $\Theta_\alpha(n)$
conversions in the worst case for every fixed $\alpha\in(0,1]$.

\section{Envy-freeness with Convertible Chores}
We now turn to the case of chores allocation.
Throughout this section, each agent $i$ has a
nonnegative additive cost $c_{i,g}$ for every chore $g$, and conversion
multiplies the cost of a converted chore by $\alpha\geq 1$. 

Different from the goods case, converting chores increases their cost, which makes it easier to share the converted chores among agents to eliminate envy. As a result, we are able to convert fewer chores to achieve envy-freeness compared to the goods case. Our main result is the following.

\begin{theorem}\label{thm:chores-upper}
For every additive chores instance and every $\alpha\geq 1$, converting at most $n-1$ chores suffices to obtain an envy-free allocation.
\end{theorem}

\begin{proof}[Proof idea]
Take an envy-free allocation \(x\) of the fully divisible chores instance
with at most \(n-1\) shared chores
\cite{bogomolnaia2016dividinggoodsorbadsadditive,sandomirskiy2022},
and convert exactly those shared chores. For each converted chore \(h\),
replace the fractional share \(x_{i,h}\) by
    $p_{i,h}
    =
    \frac{x_{i,h}}{\alpha}
    +
    \frac{1-1/\alpha}{n}$.
From the perspective
of each agent \(k\), this modification adds the same constant to the cost of every agent's bundle, so all envy comparisons are preserved and unshared chores remain integrally allocated. The full proof appears in Appendix~\ref{app:chores-upper}.
\end{proof}

Note that the proof of Theorem~\ref{thm:chores-upper} relies on computing an exact CEEI allocation for divisible chores. This can be done in polynomial time when either $n$ or $m$ is fixed~\cite{branzeisandomirskiy}, but is not known for unrestricted
$n$ and $m$. A polynomial-time construction achieving the $n-1$ conversion bound therefore remains open.

\subsection{A Linear Lower Bound}
For every fixed conversion factor $\alpha\geq1$, the upper bound of $n-1$
conversions is asymptotically tight in its dependence on the number of
agents. The following result gives a lower bound of
$\lceil(n-1)/\alpha\rceil$ conversions.

\begin{theorem}\label{thm:chores-lower}
Fix $\alpha\geq1$. For every integer $n\geq2$, there exists an additive
chores instance with $n$ agents such that every envy-free allocation requires
at least $\lceil(n-1)/\alpha\rceil$ converted chores. 
\end{theorem}
\begin{proof}[Proof sketch]
Consider $m=\lceil (n-1)/\alpha\rceil$ identical unit-cost chores. Like the goods case, similar contradiction argument arises if any chore remains unconverted. Thus all $m$ chores must be converted. The full proof appears in Appendix~\ref{app:chores-lower}.
\end{proof}

Theorems~\ref{thm:chores-upper} and~\ref{thm:chores-lower} together show that the worst-case number of conversions is $\Theta_\alpha(n)$.

\section{Efficiency with Convertible Items}
We now discuss the compatibility of envy-freeness and efficiency for both goods and chores. Recall that the concept of convertible items introduces two levels of efficiency: restricted efficiency fixes the conversion set $\D$, whereas global efficiency allows the dominating allocation to use a different conversion set. This distinction is important in both settings. We first record a positive result that applies uniformly to goods and chores.

\begin{proposition}\label{prop:full-conversion-efficiency}
For both goods division and chores division, there exists an allocation that is both EF and $\RfPO$.
\end{proposition}

\begin{proof}
Convert every item, so that $\D=M$. Every item is now divisible with agent $i$'s value for each unit of item $g$ is $\alpha v_i(g)$ in the goods case, and $\alpha c_i(g)$ for chores.
It is known that a fully divisible additive instance consisting entirely of goods or entirely of chores admits a competitive-equilibrium-with-equal-incomes (CEEI) allocation, which is both envy-free and fractionally Pareto optimal~\cite{bogomolnaia2016dividinggoodsorbadsadditive}.
Since the conversion set is fixed to $\D=M$, fractional Pareto optimality in this instance is exactly $\RfPO$.
\end{proof}

Proposition~\ref{prop:full-conversion-efficiency} does not imply that EF and R-PO are always compatible whenever the conversion set $\D$ is fixed. 
In other words, there may exist a fixed conversion set $\D$ such that every EF allocation is Pareto dominated under the same conversion set.
This is shown by the following theorem.

\begin{theorem}\label{thm:ef-rpo-incompatible}
For every $n\geq3$, the following statements hold:
\begin{enumerate}
    \item for every $0<\alpha\leq1$, there exists a mixed goods instance
    $\Conv(M,\D)$ that admits an envy-free allocation, but every envy-free
    allocation is Pareto dominated under the same conversion set;
    \item for every $\alpha\geq1$, there exists a mixed chores instance
    $\Conv(M,\D)$ with the same property.
\end{enumerate}
In particular, $\EF$ and $\RPO$ are incompatible in general mixed instances.
\end{theorem}
Allowing the dominating allocation to change the conversion set does not
restore compatibility: costly conversion may be necessary for
envy-freeness, yet render every EF allocation globally Pareto dominated.
This incompatibility already arises with two agents.

\begin{theorem}[Failure of EF and G-PO under costly conversion]
\label{thm:ef-gpo-incompatibility}
For two agents, the following statements hold:
\begin{enumerate}
    \item for every $0<\alpha<1$, there exists an additive goods instance
    that admits an envy-free allocation, but every envy-free allocation is
    globally Pareto dominated;
    \item for every $\alpha>1$, there exists an additive chores instance
    with the same property.
\end{enumerate}
In particular, under costly conversion, $\EF$ and $\GPO$ are incompatible.
\end{theorem}
Full proofs of Theorems~\ref{thm:ef-rpo-incompatible}
and~\ref{thm:ef-gpo-incompatibility} appear in Appendices~\ref{app:ef-rpo} and~\ref{app:ef-gpo} respectively. Together,
Theorems~\ref{thm:ef-rpo-incompatible}
and~\ref{thm:ef-gpo-incompatibility} identify two distinct limitations of
the positive result in Proposition~\ref{prop:full-conversion-efficiency}:
even with a fixed conversion set, fairness may conflict with Pareto
efficiency, and allowing the conversion set to vary does not resolve the
conflict when conversion is costly. 

\section{Conclusion}

This work studies fair division with convertible items, where initially indivisible goods or chores may be converted into divisible resources subject to a multiplicative penalty. 
For both goods and chores, we show that envy-freeness can always be achieved with a linear number of conversions in the number of agents, and that this linear dependence is asymptotically tight.
We also discuss the compatibility between envy-freeness and efficiency, and show that they may be incompatible under costly conversion.

There are several future directions. One natural question is to determine the exact number of conversions required.
For goods division, our upper bound is of order $n/\alpha$, whereas the current lower bound is approximately $n\ln(1/\alpha)/(1-\alpha)$, which behaves as $n\ln(1/\alpha)$ when $\alpha$ approaches zero. Closing this gap would reveal whether the stronger dependence on $\alpha$ in our reserve-block construction is necessary or is an artifact of the reserve-block construction. Even for two agents, the exact bound remains open when $\alpha<1/3$.

From a computational perspective, it would be interesting to study the complexity of finding an envy-free allocation that minimizes the number of conversions, or more generally the total value lost through conversion. Other future directions include stronger efficiency requirements, heterogeneous or item-specific conversion penalties, instances containing both goods and chores, and valuation classes beyond additivity. Overall, we believe that treating divisibility as an endogenous and costly decision provides a rich framework for studying fair division and opens up many avenues for future research.

\section*{Acknowledgments}
This work was supported by the Ministry of Education, Singapore, under its Academic Research Fund Tier 1 (RG25/26). We also thank the reviewers for their valuable feedback and constructive suggestions, which helped improve the quality and clarity of this paper.

\bibliographystyle{plainnat}
\bibliography{references}

\clearpage
\appendix
\section{Additional Material for Preliminaries}
\subsection{Proof of Lemma~\ref{lem:perturbation}}
\label{app:perturbation}
\begin{proof}
We prove the statement for goods. The chores case follows from the same argument after reversing the EF inequalities.

For each integer $\tau \ge 1$, let
\[
    A^{(\tau)}
    =
    \Bigl(
        \D^{(\tau)},\,
        (\R_i^{(\tau)})_{i \in N},\,
        p^{(\tau)}
    \Bigr)
\]
be an EF mixed allocation for the perturbed instance $v^{(\tau)}$, where
$\D^{(\tau)} \subseteq M$ is the set of converted goods, with
$|\D^{(\tau)}| \le K$; the sets
\[
    \R_1^{(\tau)},\ldots,\R_n^{(\tau)}
\]
form an integral allocation of the unconverted goods
$M \setminus \D^{(\tau)}$; and, for each converted good
$h \in \D^{(\tau)}$, the fractional shares satisfy
\[
    p_{i,h}^{(\tau)} \ge 0
    \qquad\text{and}\qquad
    \sum_{i \in N} p_{i,h}^{(\tau)} = 1 .
\]
For notational clarity, write $u_i^{(\tau)}$ for agent $i$'s utility in the
perturbed instance. Thus, for every pair of agents $i,j \in N$,
\[
    u_i^{(\tau)}(A_j^{(\tau)})
    =
    \sum_{g \in \R_j^{(\tau)}} v_{i,g}^{(\tau)}
    +
    \alpha \sum_{h \in \D^{(\tau)}}
        p_{j,h}^{(\tau)} v_{i,h}^{(\tau)} .
\]
Since $A^{(\tau)}$ is EF for the perturbed instance, we have
\[
    u_i^{(\tau)}(A_i^{(\tau)})
    \ge
    u_i^{(\tau)}(A_j^{(\tau)})
    \qquad
    \forall i,j \in N .
\]

We now pass to the limit as $\tau \to \infty$. Since $M$ is finite, there are
only finitely many subsets $\D \subseteq M$ with $|\D| \le K$. Hence, by the
pigeonhole principle, there exists an infinite subsequence, denoted
$(\tau_t)_{t \ge 1}$, and a fixed set $\D^* \subseteq M$ such that
\[
    \D^{(\tau_t)} = \D^*
    \qquad
    \forall t .
\]
In particular, $|\D^*| \le K$.

Once $\D^*$ is fixed, the unconverted set $M \setminus \D^*$ is fixed. There
are only finitely many integral allocations of $M \setminus \D^*$ among the
$n$ agents. Therefore, by passing to a further subsequence if necessary, we
may assume that there exists a fixed integral allocation
\[
    \R_1^*,\ldots,\R_n^*
\]
of $M \setminus \D^*$ such that
\[
    \R_i^{(\tau_t)} = \R_i^*
    \qquad
    \forall i \in N,\ \forall t .
\]

It remains to take limits of the fractional shares of the converted goods.
For each $h \in \D^*$, the vector
\[
    \bigl(p_{1,h}^{(\tau_t)},\ldots,p_{n,h}^{(\tau_t)}\bigr)
\]
lies in the simplex
\[
    \Delta_n
    :=
    \left\{
        x \in \mathbb{R}_{\ge 0}^n :
        \sum_{i \in N} x_i = 1
    \right\}.
\]
Hence
\[
    p^{(\tau_t)} \in \prod_{h \in \D^*} \Delta_n .
\]
The product $\prod_{h \in \D^*} \Delta_n$ is compact. Therefore, after passing
to a further subsequence, still denoted $(\tau_t)_{t \ge 1}$, there exists
$p^* = (p_{i,h}^*)_{i \in N, h \in \D^*}$ such that
\[
    p^{(\tau_t)} \to p^* .
\]
Since each simplex is closed, the limit $p^*$ is feasible:
\[
    p_{i,h}^* \ge 0
    \qquad\text{and}\qquad
    \sum_{i \in N} p_{i,h}^* = 1
    \qquad
    \forall h \in \D^* .
\]
Thus
\[
    A^*
    :=
    \Bigl(
        \D^*,\,
        (\R_i^*)_{i \in N},\,
        p^*
    \Bigr)
\]
is a valid mixed allocation for the original instance.

We claim that $A^*$ is EF under the original valuations. Since
\[
    v_{i,g}^{(\tau_t)}
    =
    v_{i,g} + \frac{1}{\tau_t}
    \to
    v_{i,g}
    \qquad
    \forall i \in N,\ g \in M,
\]
and since
\[
    p_{i,h}^{(\tau_t)} \to p_{i,h}^*
    \qquad
    \forall i \in N,\ h \in \D^*,
\]
we have, for every $i,j \in N$,
\[
\begin{aligned}
    u_i^{(\tau_t)}(A_j^{(\tau_t)})
    &=
    \sum_{g \in \R_j^*} v_{i,g}^{(\tau_t)}
    +
    \alpha \sum_{h \in \D^*}
        p_{j,h}^{(\tau_t)} v_{i,h}^{(\tau_t)}
    \\
    &\longrightarrow
    \sum_{g \in \R_j^*} v_{i,g}
    +
    \alpha \sum_{h \in \D^*}
        p_{j,h}^* v_{i,h}
    \\
    &=
    u_i(A_j^*),
\end{aligned}
\]
where $u_i$ denotes utility in the original instance.

For every $t$, envy-freeness of $A^{(\tau_t)}$ gives
\[
    u_i^{(\tau_t)}(A_i^{(\tau_t)})
    \ge
    u_i^{(\tau_t)}(A_j^{(\tau_t)})
    \qquad
    \forall i,j \in N .
\]
Taking limits preserves the inequality, so
\[
    u_i(A_i^*) \ge u_i(A_j^*)
    \qquad
    \forall i,j \in N .
\]
Therefore $A^*$ is EF for the original instance. Moreover, since
$|\D^*| \le K$, the allocation $A^*$ converts at most $K$ goods. This proves
the lemma.
\end{proof}

\subsection{Incomparability of G-PO and R-fPO}
\label{app:efficiency-notions}
\begin{example}\label{ex:efficiency-notions}
Let $\alpha=1/2$ and consider two agents and two goods.

First, suppose the values are
\[
\begin{array}{c|cc}
 & g_1 & g_2\\ \midrule
1 & 2 & 1\\
2 & 1 & 2
\end{array}
\]
and $\D=\{g_1\}$. Assigning $g_i$ to agent $i$ is $\RfPO$: at the
effective values $(1,1)$ and $(1/2,2)$, this allocation maximizes the
sum of utilities even when both goods are divisible. It is not $\GPO$,
however, since leaving $g_1$ unconverted raises agent~1's utility from $1$
to $2$ without affecting agent~2. Thus $\RfPO$ does not imply $\GPO$.

Conversely, suppose $\D=\emptyset$ and the values are
\[
\begin{array}{c|cc}
 & g_1 & g_2\\ \midrule
1 & 1 & 3\\
2 & 2 & 3.
\end{array}
\]
The allocation assigning $g_i$ to agent $i$, with utility profile $(1,3)$,
is $\GPO$: no discrete reallocation dominates it, and converting either good
halves its value and cannot produce a dominating allocation. Yet it is not
$\RfPO$. Fractionally transferring half of $g_1$ to agent~2 and one quarter
of $g_2$ to agent~1 changes the utility profile to $(5/4,13/4)$, strictly
improving both agents. Thus $\GPO$ does not imply $\RfPO$.
\end{example}

\section{Omitted Proofs for Convertible Goods}
\label{app:goods}
\subsection{Proof of Proposition~\ref{prop:two-agents}}
\label{app:two-agents}
\begin{proof}
By the definition of $K$,
\[
    \alpha\geq \frac{1}{2K-1}.
\]
Let agent~$1$ order the goods as
\[
    v_1(g_1)\geq v_1(g_2)\geq\cdots\geq v_1(g_m).
\]
If $m\leq K$, convert all goods and divide each of them equally.

Suppose that $m>K$. Let
\[
    a_r:=v_1(g_r),
    \qquad
    S_j:=\sum_{r=1}^j a_r.
\]
Agent~$1$ partitions the tail
\[
    \{g_{K+1},\ldots,g_m\}
\]
into two bundles $P$ and $Q$ by assigning the goods in decreasing
order to the currently less valuable bundle. Writing
\[
    \delta:=|v_1(P)-v_1(Q)|,
\]
we have
\[
    \delta\leq a_{K+1}\leq a_K.
\]
Indeed, if the current difference is $d$ and the next good has value
$a_r$, assigning it to the less valuable bundle changes the difference
to $|d-a_r|\leq \max\{d,a_r\}$. Since the tail is processed in
nonincreasing order, the final difference is at most $a_{K+1}$.

First suppose that
\[
    \delta\leq \alpha S_K.
\]
Convert $g_1,\ldots,g_K$. Their total effective value to agent~$1$
is $T:=\alpha S_K$. Give converted value $(T+\delta)/2$ to the less
valuable of $P$ and $Q$, and $(T-\delta)/2$ to the more valuable one.
These amounts are nonnegative and sum to $T$, so they can be realized
by fractional shares of the converted goods and make the two mixed
bundles equal in value to agent~$1$.

It remains to consider
\[
    \delta>\alpha S_K.
\]
Convert only $g_1,\ldots,g_{K-1}$ and assign the unconverted good
$g_K$ to the less valuable of $P$ and $Q$. Since $\delta\leq a_K$,
the resulting difference is $a_K-\delta$. Moreover,
\[
\begin{aligned}
    a_K-\delta
    &<
    a_K-\alpha(S_{K-1}+a_K)\\
    &=
    (1-\alpha)a_K-\alpha S_{K-1}.
\end{aligned}
\]
Since $S_{K-1}\geq (K-1)a_K$ and
$\alpha\geq 1/(2K-1)$, we have
\[
    (1-\alpha)a_K
    \leq
    2\alpha(K-1)a_K
    \leq
    2\alpha S_{K-1}.
\]
Consequently,
\[
    a_K-\delta
    \leq
    \alpha S_{K-1}.
\]
Writing $T':=\alpha S_{K-1}$, give converted value
$(T'+a_K-\delta)/2$ to the less valuable bundle and
$(T'-a_K+\delta)/2$ to the more valuable bundle. These shares are
feasible and eliminate the remaining difference.

In either case, agent~$1$ constructs two mixed bundles of equal
value. Agent~$2$ chooses her preferred bundle, and agent~$1$ receives
the other. The resulting allocation is envy-free. The construction is polynomial-time: it only requires sorting the goods, greedily partitioning the tail, and scanning the converted goods to realize the prescribed value split.
\end{proof}

\subsection{Proof of Lemma~\ref{lem:subsidy-compatible-conversion}}
\label{app:subsidy-conversion}
\begin{proof}
Fix normalization factors $(\beta_i)_{i\in N}$ and bounds
$(q_h)_{h\in\D}$ witnessing subsidy-compatibility, and write
\[\widehat v_i=v_i/\beta_i.\]

We use the following known subsidy result for normalized indivisible goods~\cite{onedollar}:
if $0\leq \widehat v_i(g)\leq 1$ for every agent $i$ and good $g$, then there exist
an integral allocation $(\R_i)_{i\in N}$ and subsidies $s_i\in[0,1]$ such that
\[
    \sum_{g \in \R_i} \widehat v_i(g)+s_i
    \geq
    \sum_{g \in \R_j} \widehat v_i(g)+s_j
    \qquad
    \forall i,j\in N.
\]
Apply this known result to the indivisible instance on the unreserved goods
$M\setminus \D$. This is valid because the definition of a subsidy-compatible
reserve system guarantees that every unreserved good has normalized value at
most one for every agent. We obtain an integral allocation $(\R_i)_{i\in N}$ of
$M\setminus \D$ and subsidies $s_i\in[0,1]$ satisfying the subsidy result.

We now use the converted reserve blocks to implement these subsidies. For
each agent $i$, define
\[
    C_i:=\alpha\sum_{h\in H_i}q_h.
\]
By subsidy-compatibility, $C_i\geq 1$. Hence
\[
    \lambda_i:=\frac{s_i}{C_i}
\]
lies in $[0,1]$.

For every good $h\in H_i$, allocate a fraction $\lambda_i$ of $h$ to agent
$i$. In the normalized instance, this targeted fraction gives agent $i$
value exactly
\[
    \alpha\sum_{h\in H_i}\lambda_i \widehat v_i(h)
    =
    \alpha\sum_{h\in H_i}\lambda_i q_h
    =
    \lambda_i C_i
    =
    s_i.
\]
Moreover, for any evaluating agent $k$, the value of this targeted part of
agent $i$'s reserve block is at most
\[
    \alpha\sum_{h\in H_i}\lambda_i \widehat v_k(h)
    \leq
    \alpha\sum_{h\in H_i}\lambda_i q_h
    =
    s_i.
\]

It remains to allocate the residual fraction $1-\lambda_i$ of each good in
$H_i$. Split every residual fraction equally among all agents. For any fixed
evaluating agent $k$, this equal residual split contributes the same value to
every recipient's bundle; denote this common contribution by $E_k$.

Let $\widehat u_i$ denote agent $i$'s utility under the normalized valuation
$\widehat v_i$. Let $A_i$ be the final mixed bundle of agent $i$, consisting of the
unconverted goods $\R_i$, the targeted fraction of her reserve block, and her
equal share of all residual fractions. For every pair of agents $i,j$,
agent $i$ evaluates her own final bundle as
\[
    \widehat u_i(A_i)
    =
    \sum_{g \in \R_i} \widehat v_i(g)+s_i+E_i,
\]
while she evaluates agent $j$'s final bundle as at most
\[
    \widehat u_i(A_j)
    \leq
    \sum_{g \in \R_j} \widehat v_i(g)+s_j+E_i.
\]
The subsidy inequality gives
\[
    \sum_{g \in \R_i} \widehat v_i(g)+s_i
    \geq
    \sum_{g \in \R_j} \widehat v_i(g)+s_j.
\]
Therefore
\[
    \widehat u_i(A_i)\geq \widehat u_i(A_j)
    \qquad
    \forall i,j\in N.
\]
Finally, $v_i=\beta_i\widehat v_i$ implies
$u_i(A_j)=\beta_i\widehat u_i(A_j)$ for every $i,j$. Since $\beta_i>0$,
the same envy comparisons hold under the original valuations. Hence the
constructed mixed allocation is envy-free.
\end{proof}

\subsection{Polynomial-Time Construction for
Theorem~\ref{thm:goods-upper}}
\label{app:polynomial-time}

For nonnegative valuations, the perturbation argument
proves existence but is not directly algorithmic.
We give a Hall-peeling procedure that handles zero
valuations without perturbation.

Let
$L:=\left\lceil\frac{1}{\alpha}\right\rceil$.
For sets of agents $A\subseteq N$ and goods $G\subseteq M$, consider
the positive-support bipartite graph
\[
E(A,G):=\{(i,g)\in A\times G:v_i(g)>0\}.
\]
An $L$-matching saturating $A$ is a family of pairwise disjoint
sets $(H_i)_{i\in A}$ such that
\[
H_i\subseteq G,\qquad |H_i|=L,\qquad
v_i(h)>0\quad\text{for every }h\in H_i.
\]
By the standard max-flow formulation of Hall's theorem with demand
$L$, such a matching exists if and only if
\[
|\Gamma_G(S)|\ge L|S|
\qquad\text{for every }S\subseteq A,
\]
where
\[
\Gamma_G(S):=
\{g\in G:\text{there exists }i\in S\text{ with }v_i(g)>0\}.
\]
Moreover, a maximum-flow computation either finds such a matching
or returns a nonempty set $S\subseteq A$ satisfying
\[
|\Gamma_G(S)|<L|S|.
\]

Initially, let
\[
A=N,\qquad G=M,\qquad P=\varnothing.
\]
While the positive-support graph on $(A,G)$ has no $L$-matching
saturating $A$, find a Hall-deficient set $S\subseteq A$ and update
\[
P\leftarrow P\cup\Gamma_G(S),\qquad
A\leftarrow A\setminus S,\qquad
G\leftarrow G\setminus\Gamma_G(S).
\]
Since each iteration removes at least one agent, the procedure
terminates after at most $n$ iterations.

Let $A^*$ and $G^*$ be the final sets of active agents and remaining
goods, and let
$R:=N\setminus A^*$
be the set of peeled agents. Suppose that the successive peeled
agent sets are $S_1,\ldots,S_t$, and write
\[
P_r:=\Gamma_{G_r}(S_r)
\]
for the goods removed in iteration $r$. The sets $S_r$ and $P_r$
are pairwise disjoint, and
$|P_r|<L|S_r|$
in every iteration. Consequently,
\[
|P|
=\sum_{r=1}^t|P_r|
<
L\sum_{r=1}^t|S_r|
=L|R|
\]
whenever at least one agent is peeled.

Furthermore, every peeled agent assigns value zero to every good
remaining in $G^*$. Indeed, when an agent in $S_r$ is peeled, all
goods that she values positively among the then-remaining goods
belong to $\Gamma_{G_r}(S_r)$ and are removed in that iteration.
Hence
\[
v_i(g)=0
\qquad
\text{for every }i\in R\text{ and }g\in G^*.
\tag{1}
\]

If $A^*\neq\varnothing$, the stopping condition guarantees an
$L$-matching saturating $A^*$. We now run the assignment program
from Lemma~\ref{lem:exist-compatible-reserve} on the positive edges of the subinstance
$(A^*,G^*)$. The proof of Lemma~\ref{lem:exist-compatible-reserve} applies without change: constraints
corresponding to zero-valued edges may simply be omitted, since the
required upper-bound inequalities on such edges hold automatically.
We therefore obtain a subsidy-compatible reserve block of size $L$
for every agent in $A^*$. Lemma~\ref{lem:subsidy-compatible-conversion} then produces an envy-free
allocation of $G^*$ among the active agents while converting exactly
$L|A^*|$ reserve goods. Peeled agents receive no goods from $G^*$. If
$A^*=\varnothing$, allocate the goods in $G^*$ arbitrarily without
conversion; by~(1), every agent values all of them at zero.

Finally, convert every good in $P$ and divide each of these goods
equally among all $n$ agents. From the perspective of any fixed
agent, this adds the same value to every bundle. A peeled agent
values every good in $G^*$ at zero by~(1), and is therefore
indifferent among all bundles. An active agent does not envy another
active agent by Lemma~\ref{lem:subsidy-compatible-conversion}, and does not envy a peeled agent because
both receive the same share of $P$, while the peeled agent receives
no good from $G^*$.

Thus the resulting allocation is envy-free. Its number of converted
goods is
\[
|P|+L|A^*|
\le L|R|+L|A^*|
=nL.
\]
The construction uses at most $n$ maximum-flow computations,
followed by one bipartite $b$-matching program and one application
of the one-dollar subsidy algorithm, and therefore runs in
polynomial time.

\subsection{Proof of Theorem~\ref{thm:goods-lower}}
\label{app:goods-lower}
\begin{proof}
Fix $n\geq 2$, and define
\[
    \gamma
    :=
    \frac{n-1+\alpha}{n}
    =
    1-\frac{1-\alpha}{n}.
\]
Because $\alpha<1$, we have $\alpha<\gamma<1$. Let $m$ be the largest
positive integer satisfying
\[
    \gamma^m>\alpha.
\]
Consider $m$ goods $g_1,\ldots,g_m$, with identical additive valuations
across agents given by
\[
    v(g_r)=\frac{\gamma^{r-1}}{n}
    \qquad
    \text{for } r=1,\ldots,m.
\]

We first show that every envy-free allocation must convert all $m$ goods.
Consider any set $\D\subseteq M$ of converted goods, and let $\R:=M\setminus \D$
denote the unconverted goods. Write
\[
    X:=v(\R),
    \qquad
    Y:=v(M).
\]
After converting the goods in $\D$, the total value available in the mixed
instance is
\[
    T
    =
    X+\alpha(Y-X)
    =
    \alpha Y+(1-\alpha)X.
\]
Because all agents have identical valuations, envy-freeness implies that all
agents receive the same value. Thus each agent must receive exactly
\[
    \frac{T}{n}
    =
    \frac{\alpha Y+(1-\alpha)X}{n}.
\]

Suppose, toward a contradiction, that not all goods are converted. Then
$\R\neq\emptyset$. Let $g_r$ be the most valuable unconverted good. Equivalently, $r=\min\{t:g_t\in \R\}$.
Then
\[
    v(g_r)=\frac{\gamma^{r-1}}{n},
\]
and since the values are decreasing in $r$,
\[
    \R\subseteq \{g_r,g_{r+1},\ldots,g_m\}.
\]
Using $n(1-\gamma)=1-\alpha$, we obtain
\[
    X
    \leq
    \sum_{t=r}^{m}\frac{\gamma^{t-1}}{n}
    =
    \frac{\gamma^{r-1}(1-\gamma^{m-r+1})}{1-\alpha},
\]
and similarly,
\[
    Y
    =
    \sum_{t=1}^{m}\frac{\gamma^{t-1}}{n}
    =
    \frac{1-\gamma^m}{1-\alpha}.
\]
Hence
\[
\begin{aligned}
    T
    &=
    \alpha Y+(1-\alpha)X  \\
    &\leq
    \frac{\alpha(1-\gamma^m)}{1-\alpha}
    +
    \gamma^{r-1}(1-\gamma^{m-r+1}).
\end{aligned}
\]
Since $\gamma^m>\alpha$, we have
\[
    \frac{\alpha(1-\gamma^m)}{1-\alpha}<\gamma^m.
\]
It follows that
\[
    T
    <
    \gamma^m+\gamma^{r-1}(1-\gamma^{m-r+1})
    =
    \gamma^{r-1}.
\]
Consequently,
\[
    \frac{T}{n}
    <
    \frac{\gamma^{r-1}}{n}
    =
    v(g_r).
\]
But $g_r$ is unconverted and therefore indivisible. Whichever agent receives
$g_r$ obtains value at least $v(g_r)>T/n$, contradicting the equal-value
condition imposed by envy-freeness. Therefore $\R=\emptyset$, so every good
must be converted.

It remains to estimate $m$. Since $0<\alpha<\gamma<1$, its definition gives
\[
    m
    =
    \left\lceil
        \frac{\ln \alpha}{\ln \gamma}
    \right\rceil
    -1
    =
    \left\lceil
        \frac{\ln(1/\alpha)}
        {-\ln\left(1-\frac{1-\alpha}{n}\right)}
    \right\rceil
    -1.
\]
For fixed $\alpha\in(0,1)$, Taylor expansion gives
\[
    -\ln\left(1-\frac{1-\alpha}{n}\right)
    =
    \frac{1-\alpha}{n}
    +
    O_\alpha\left(\frac{1}{n^2}\right).
\]
Consequently,
\[
    m
    =
    \left(
        \frac{\ln(1/\alpha)}{1-\alpha}
        +o(1)
    \right)n.
\]
In particular, this yields an $\Omega_\alpha(n)$
lower bound.
\end{proof}

\section{Omitted Proofs for Convertible Chores}
\label{app:chores}

\subsection{Proof of Theorem~\ref{thm:chores-upper}}
\label{app:chores-upper}
\begin{proof}
The case $n=1$ is immediate. In the following we assume $n\geq2$. 
Let us first consider an imaginary instance in which all chores are fully divisible, and we aim to find an envy-free allocation with the least number of chores that are shared among agents.
Call a chore \emph{shared} if at least two agents receive positive fractions of it.
Under this setting, a sparse-sharing theorem
guarantees an envy-free allocation $x$ of the fully divisible
chores instance with at most $n-1$
sharings~\cite{bogomolnaia2016dividinggoodsorbadsadditive,sandomirskiy2022}.
Let
\[
\D:=\{g\in M:g\text{ is shared in }x\}.
\]
Every shared chore contributes at least one sharing, therefore $|\D|\leq n-1$.

Convert exactly the chores in $\D$. Every chore in $M\setminus\D$ is
unshared in $x$ and is therefore allocated integrally as in $x$. For each
converted chore $h\in\D$, shrink every share by a factor of $\alpha$ and
distribute the residual fraction equally. Thus agent $i$ receives
\[
    p_{i,h}
    :=
    \frac{x_{i,h}}{\alpha}
    +
    \frac{1-1/\alpha}{n}.
\]
These fractions are nonnegative because $\alpha\geq1$, and they allocate
each converted chore completely:
\[
    \sum_{i\in N}p_{i,h}
    =
    \frac{1}{\alpha}\sum_{i\in N}x_{i,h}
    +1-\frac{1}{\alpha}
    =
    1.
\]

Let $A$ be the resulting mixed allocation. Fix an evaluating agent $k$ and
a recipient $j$. Agent $k$'s cost for agent $j$'s bundle is
\[
\begin{aligned}
u_k(A_j)
&=
\sum_{g\notin \D}x_{j,g}c_{k,g}
+
\alpha\sum_{h\in \D}p_{j,h}c_{k,h}\\
&=
\sum_{g\notin \D}x_{j,g}c_{k,g}
+
\alpha\sum_{h\in \D}
\left(
\frac{x_{j,h}}{\alpha}
+
\frac{1-1/\alpha}{n}
\right)c_{k,h}\\
&=
\sum_{g\notin \D}x_{j,g}c_{k,g}
+
\sum_{h\in \D}x_{j,h}c_{k,h}
+
\frac{\alpha-1}{n}\sum_{h\in \D}c_{k,h}\\
&=
\sum_{g\in M}x_{j,g}c_{k,g}
+
B_k,
\end{aligned}
\]
where
\[
B_k := \frac{\alpha-1}{n}\sum_{h\in \D}c_{k,h}.
\]

The additive term $B_k$ depends on the evaluating agent $k$ but not on the
recipient $j$. Therefore, for every $j\in N$,
\[
\begin{aligned}
u_k(A_k)-u_k(A_j)
&=
\sum_{g\in M}(x_{k,g}-x_{j,g})c_{k,g}\\
&\le0,
\end{aligned}
\]
where the last inequality follows from the envy-freeness of $x$. Only the
chores in $\D$ are converted, and $|\D|\leq n-1$, completing the proof.
\end{proof}

\subsection{Proof of Theorem~\ref{thm:chores-lower}}
\label{app:chores-lower}
\begin{proof}
Fix $n\geq2$, and let
\[
    m:=\left\lceil\frac{n-1}{\alpha}\right\rceil.
\]
Consider $m$ chores that have identical unit cost for every agent:
\[
    c_i(g)=1
    \qquad
    \forall i\in N,\ \forall g\in M.
\]

We claim that every envy-free allocation must convert all $m$ chores.
Suppose instead that exactly $t\leq m-1$ chores are converted. The total
effective cost of all chores is
\[
    T
    =
    (m-t)+\alpha t
    =
    m+(\alpha-1)t.
\]
Since $\alpha\geq1$ and $t\leq m-1$,
\[
    T
    \leq
    m+(\alpha-1)(m-1)
    =
    \alpha(m-1)+1.
\]
By the definition of $m$, we have $m-1<\frac{n-1}{\alpha}$,
and hence $T<n$.

Because all agents have identical costs, envy-freeness forces every agent to
incur the same cost, namely $T/n<1$. Yet at least one chore remains
unconverted, and its recipient incurs cost at least one, a contradiction.
Thus every envy-free allocation converts all $m$ chores.

Conversely, converting all $m$ chores and dividing each of them equally
among the agents yields an envy-free allocation. Therefore the instance
requires exactly $\lceil(n-1)/\alpha\rceil$ conversions.
\end{proof}

\section{Omitted Proofs for Efficiency Results}
\label{app:efficiency}

\subsection{Proof of Theorem~\ref{thm:ef-rpo-incompatible}}
\label{app:ef-rpo}
\begin{proof}
We give separate constructions for goods and chores.

\paragraph{Goods.}
Let the agents be $N=\{0,1,\ldots,n-1\}$, where agent $0$ is a
dummy agent and agents $1,\ldots,n-1$ are active agents. There are
$n$ unconverted goods
\[
\R=\{g_1,\ldots,g_n\}
\]
and one converted good
\[
\D=\{h\}.
\]
Choose $\varepsilon>0$ such that
\[
\alpha\varepsilon<1.
\]
The dummy agent values every good at zero. Every active agent has
identical values
\[
v_i(g)=1 \quad\text{for }g\in \R,
\qquad
v_i(h)=\varepsilon.
\]
Thus the converted good has effective value $\alpha\varepsilon$ to every
active agent.

An envy-free allocation exists. Give one unconverted good to every
agent, including the dummy agent, and split the converted good
equally among the active agents. All active agents receive the same
utility, and their utility is at least the value $1$ that they assign
to the dummy agent's bundle. The dummy agent is indifferent among
all bundles.

Now consider an arbitrary envy-free allocation. For each agent $j$,
let
\[
y_j=|A_j\cap \R|,
\qquad
x_j=p_{j,h}.
\]
For any two active agents $a$ and $b$, identical valuations and
envy-freeness in both directions imply
\[
y_a+\alpha\varepsilon x_a
=
y_b+\alpha\varepsilon x_b.
\]
The converted good contributes less than one unit of utility and therefore
cannot compensate for a one-unit difference in the number of unconverted
goods. Formally, if $y_a\neq y_b$, then $|y_a-y_b|\geq1$, whereas
\[
\alpha\varepsilon|x_a-x_b|
\leq \alpha\varepsilon<1,
\]
a contradiction. Hence all active agents receive the same number
$y$ of unconverted goods. Consequently,
\[
n=y_0+(n-1)y.
\]
If $y_0=0$, then $n=(n-1)y$, which is impossible for an integer
$y$ when $n\geq 3$. Therefore the dummy agent receives at least
one unconverted good.

Moving such a good from the dummy agent to any active agent strictly
improves that active agent and leaves every other agent's utility
unchanged, including the dummy agent's zero utility. Thus every
envy-free allocation is Pareto dominated under the same conversion
set.
\paragraph{Chores.}
Again let $N=\{0,1,\ldots,n-1\}$, with dummy agent $0$ and active
agents $1,\ldots,n-1$. There are $n-1$ unconverted chores
\[
\R=\{a,b_1,\ldots,b_{n-2}\}
\]
and one converted chore,
\[
\D=\{h\}.
\]
Every active agent has cost one for every chore:
\[
c_i(g)=1
\qquad
\text{for every active agent }i\text{ and every }g\in \R\cup \D.
\]
The dummy agent has costs
\[
c_0(a)=1,
\qquad
c_0(g)=0 \quad\text{for every }g\in (\R \cup \D) \setminus\{a\}.
\]

An envy-free allocation exists. Give one unconverted chore to each
active agent and give the converted chore to the dummy agent. Every
active agent incurs cost $1$ and evaluates the dummy agent's bundle
at cost $\alpha\geq1$. The dummy agent incurs zero cost and
therefore does not envy any active agent.

Consider any envy-free allocation. The distinguished chore $a$
cannot be assigned to the dummy agent. Otherwise, the dummy agent
would incur cost $1$, while she would evaluate every active agent's
bundle at cost zero, contradicting envy-freeness.

Thus some active agent $i^*$ receives $a$ and incurs cost at least $1$.
Since all active agents have identical costs, envy-freeness in both
directions implies that all active agents incur the same cost.
Because $n\geq3$, there is another active agent $j\neq i^*$. This agent does
not receive $a$ and, because her cost is at least one, must receive a positive
amount of chores from
\[
\{b_1,\ldots,b_{n-2},h\}.
\]
Every such chore has zero cost to the dummy agent. Transfer the
entire bundle of agent $j$, including any fractional share of $h$, to the
dummy agent. This transfer keeps the conversion set fixed. Agent $j$'s cost
falls strictly to zero, the dummy agent's cost remains zero, and all other
agents are unaffected. Hence the original allocation is Pareto dominated
under the same conversion set.
\end{proof}

\subsection{Proof of Theorem~\ref{thm:ef-gpo-incompatibility}}
\label{app:ef-gpo}
\begin{proof}
We again give separate constructions.

\paragraph{Goods.}
Fix $r$ such that
\[
\alpha<r<1.
\]
There are two goods $g_1,g_2$, and both agents have identical
values
\[
v(g_1)=1,
\qquad
v(g_2)=r.
\]

Without conversion, no envy-free allocation exists. If only $g_1$
is converted, its total effective value is $\alpha<r$, so the
indivisible good $g_2$ prevents the two agents from receiving equal
utility. If only $g_2$ is converted, its total effective value is
$\alpha r<1$, so the indivisible good $g_1$ similarly prevents
envy-freeness. Conversely, converting both goods and splitting each
equally is envy-free. Therefore an envy-free allocation exists, and every
such allocation converts both goods.

Since the agents have identical valuations, envy-freeness requires
them to receive equal utility. Each therefore receives half of the total
effective value,
\[
q=\frac{\alpha(1+r)}{2}.
\]
Because $r<1$ and $r>\alpha$,
\[
q<\alpha<r<1.
\]
Now leave both goods unconverted and assign one good to each agent.
The resulting utility profile is $(1,r)$, which strictly Pareto
dominates $(q,q)$. Thus no envy-free allocation is G-PO.

\paragraph{Chores.}
Choose
\[
\max\left\{0,\,2-\alpha,\,\frac{2}{\alpha}-1\right\}<r<1.
\]
Such a choice is possible because $\alpha>1$ makes every term in the
maximum strictly smaller than one. The two nonzero lower bounds ensure,
respectively, that
\[
    \frac{\alpha+r}{2}>1
    \qquad\text{and}\qquad
    \frac{\alpha(1+r)}{2}>1.
\]
There are two chores $g_1,g_2$, and both agents have identical
costs
\[
c(g_1)=1,
\qquad
c(g_2)=r.
\]
Without conversion, no envy-free allocation exists.

For a nonempty conversion set $\D$, let $C_\D$ denote the common cost in
an envy-free allocation, if one exists. Because the agents have identical
costs, envy-freeness requires both agents to incur half of the total
effective cost.

If exactly one chore is converted, equalization is possible precisely when
the total converted cost is at least the cost of the remaining indivisible
chore. The three possible nonempty conversion sets therefore satisfy
\[
\begin{array}{c|c|c}
\D & \text{condition for EF} & C_\D \\ \hline
\{g_1\} & \alpha\geq r &
    \dfrac{\alpha+r}{2}>1 \\[1ex]
\{g_2\} & \alpha r\geq1 &
    \dfrac{1+\alpha r}{2}\geq1 \\[1ex]
\{g_1,g_2\} & \text{always} &
    \dfrac{\alpha(1+r)}{2}>1
\end{array}
\]
The first and third cases always admit an envy-free allocation under our
choice of parameters; in particular, converting both chores and splitting
each equally establishes that envy-free allocations exist.

Now consider any envy-free allocation. Its cost profile is
$(C_\D,C_\D)$ for one of the conversion sets in the table. Leave both
chores unconverted and assign one chore to each agent. The resulting cost
profile is $(1,r)$. Since $r<1\leq C_\D$, this weakly improves both agents
and strictly improves at least one. The dominating allocation uses
$\D=\emptyset$, so every envy-free allocation is globally Pareto dominated.
\end{proof}

\end{document}